%% file: main.tex
\RequirePackage[T1]{fontenc}
\documentclass[conference]{IEEEtran}

\usepackage{amsmath,amsfonts}
\usepackage{comment} 
\usepackage{colortbl}
\usepackage{rotating}
\usepackage{booktabs,array,tabularx}

\usepackage{caption}
\usepackage[]{hyperref}
\usepackage{enumitem}
\usepackage{graphicx}

\usepackage{placeins} 
\usepackage{subcaption}
\usepackage[most]{tcolorbox}
\usepackage{textcomp}

\usepackage{wrapfig}
\usepackage{xcolor}
\usepackage{tikz}
\usepackage{pifont}
\usepackage{boldline}
\usepackage{multirow}
\usetikzlibrary{patterns}
\usepackage{float}

\usepackage{diagbox}
\usepackage[capitalise,nameinlink]{cleveref}

\def\BibTeX{{\rm B\kern-.05em{\sc i\kern-.025em b}\kern-.08em
    T\kern-.1667em\lower.7ex\hbox{E}\kern-.125emX}}

\input{content/symbols}
\usepackage[color=yellow]{todonotes}

\newcommand{\IDS}[0]{Falcon}

\usepackage{ifthen}
\newboolean{fullversion}
\newcommand{\fullonly}[1]{\ifthenelse{\boolean{fullversion}}{#1}{}}
\newcommand{\shortonly}[1]{\ifthenelse{\boolean{fullversion}}{}{#1}}
\setboolean{fullversion}{false}

\IEEEoverridecommandlockouts
\begin{document}
\title{Falcon: A Lifecycle-Aware Cross-Stack Ransomware Detector}

\author{\IEEEauthorblockN{ 
Prateek Sahu\IEEEauthorrefmark{1}\thanks{\IEEEauthorrefmark{1}Prateek Sahu and Alexander Cathis contributed equally to this work.}\IEEEauthorrefmark{2},\;
Alexander Cathis\IEEEauthorrefmark{1}\IEEEauthorrefmark{2},\;
Jessica Tseng\IEEEauthorrefmark{3},\;
Andreas Gerstlauer\IEEEauthorrefmark{2},\;
Mohit Tiwari\IEEEauthorrefmark{2}} 
\IEEEauthorblockA{\IEEEauthorrefmark{2}The University of Texas at Austin \;\; \IEEEauthorrefmark{3}IBM \;\; }
}

\maketitle

\begin{abstract}
\input{content/abstract}
\end{abstract}
\section{Introduction}
\input{content/intro}

\section{Ransomware Background}
\input{content/background}

\section{Input Data and Workloads}
\input{content/data}

\section{Detector Design}
\input{content/detector_design}

\section{Experimental Setup}
\input{content/setup}

\section{Evaluation and Results}
\input{content/evaluation}

\section{Discussion: Limitations and Future Work}
\input{content/discussion}

\section{Related Work}
\input{content/related_work}

\section{Acknowledgments}
\input{content/ack}

\section{Conclusion}
\input{content/conclusion}

\bibliographystyle{plain}
\bibliography{content/references}
\end{document}

%% file: content/abstract.tex
Ransomware encrypts victim files and demands payment for decryption, often accompanied by threats to leak exfiltrated data. Existing ransomware detectors frequently rely on static binary signatures, which may not generalize to future variants, motivating behavioral detection approaches. Dynamic detectors identify anomalies such as elevated encrypted network traffic and large-scale file operations. However, these behaviors also occur in benign, data-intensive enterprise workloads, including microservices and content delivery systems, leading to high false-positive rates. We address this limitation by training a detector on the characteristic ransomware attack lifecycle.

Using traces from the OpenRansom testbed~\cite{openransom}, we show that detectors based on individual signal sources -- network traces, OS system calls, or hardware performance counters -- cannot capture the complete attack lifecycle. We therefore propose \IDS{}, a cross-stack, lifecycle-aware framework that detects ransomware by monitoring signals throughout the computing stack. \IDS{} uses local multi-class classifiers to identify lifecycle stages from network, OS, and hardware behaviors. A global detector then aggregates these stage-level events using a Hidden Markov Model to determine whether their sequence matches known ransomware lifecycles.
We evaluate \IDS{} against advanced evasive cross-stack ransomware attacks modeled on MITRE threat campaigns. \IDS{} achieves ROC-AUC values above 0.99 for both complete ransomware lifecycles and stalling evasive attacks. At a threat-score threshold of 0.7, \IDS{} attains 96\% accuracy, a false-positive rate of 0.08, and a mean time-to-detection of 13.8s.

%% file: content/intro.tex
Data is a critical asset for modern organizations, making ransomware a significant threat across sectors including banking~\cite{travelex}, healthcare~\cite{Ascension,UnitedHC,NHS}, travel and entertainment~\cite{Caesar,MGM,impressa,swissport,maersk}, government~\cite{costarica,ukraine}, and other industries~\cite{CDK,JBS,Kronos,Colonial}.
Traditional antivirus software and static program-analysis tools effectively detect known ransomware using signatures and previously observed vulnerabilities. However, they often fail to identify zero-day threats and emerging ransomware variants. Consequently, runtime behavioral analysis has gained traction as an alternative. Because ransomware typically accesses and encrypts large volumes of files, existing approaches monitor file-access patterns~\cite{kharaz2016unveil} and encryption-related computations~\cite{hardlite,HASP24ransom}. Network-based approaches have also been used to identify connections to malicious servers, providing an additional layer of defense against evolving threats~\cite{multiclassifier,cusack2018machine}.

Dynamic detection methods, however, remain vulnerable to evasion. In modern cloud and enterprise environments, benign applications like microservices and content-delivery systems may exhibit ransomware-like behaviors, including high volumes of encrypted network traffic and extensive file access. Advanced ransomware can exploit this by mimicking legitimate workloads to conceal encryption and evade behavioral detectors. We address this challenge by modeling the full ransomware attack lifecycle rather than isolated encryption actions, as done in prior work~\cite{kharaz2016unveil,kharraz2017redemption,continella2016shieldfs}. Our evaluations show that modeling the lifecycle as a sequence of supporting actions, including reconnaissance and pre-exfiltration compression, improves detector accuracy: system-call-based detectors that perform well on prior encryption-stage datasets~\cite{creech2013semantic} fail on cryptographic benign workloads, while our lifecycle-aware approach filters out such false positives. We further show that no individual signal (network, syscalls, or hardware counters) provides sufficient visibility to capture all lifecycle stages, whereas a multivariate cross-stack approach can detect even evasive attacks. These results are detailed in ~\cref{subsec:motivation}, figures~\ref{fig:adfa_replication} and ~\ref{fig:heatmap}.

\begin{figure}[tb]
    \centering
    \includegraphics[trim={0.3cm 0.25cm 0.05cm 0.15cm},clip,width=\columnwidth]{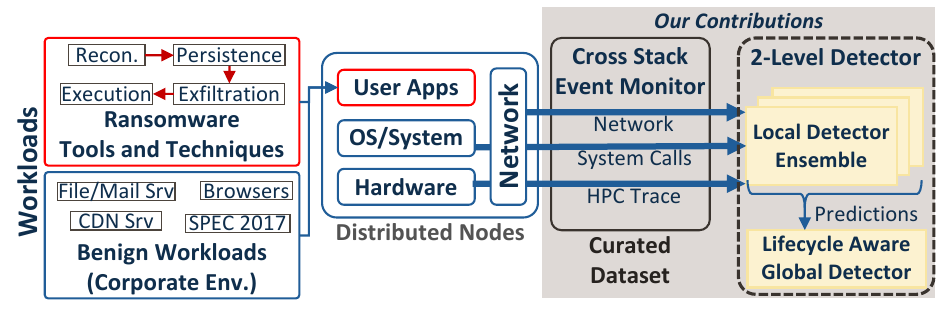}
    \caption{
    We present a lifecycle-aware ransomware detection framework that combines local monitors of system signals with a global model over key attack stages. cross-stack monitoring outperforms single-layer detection, enabling robust identification of attack chains.
    }
    \label{fig:detector_arch_1}
\end{figure}

\textbf{In this paper}, we present \IDS{}, a lifecycle-aware (LA), cross-stack ransomware detector(\cref{fig:detector_arch_1}) that addresses two limitations of prior ransomware intrusion-detection systems: their focus on encryption activity rather than complete attack lifecycles, and their limited use of cross-stack signals needed to observe those lifecycles.

\IDS{} uses a two-stage architecture. Local detectors (LD) independently analyze network, system, and hardware signals to identify lifecycle stages, and a programmable Hidden Markov Model (HMM)-based global detector (GD) aggregates these stage-level outputs. Evaluated on synthesized traces representing diverse ransomware campaigns, the GD recognizes attack chains and achieves ROC-AUC above 0.99 against end-to-end ransomware lifecycles that evade density-based baselines through stalling. \IDS{} also remains effective against more evasive lifecycles that omit optional stages, achieving ROC-AUC values of 0.95 and 0.75 when one and two of four stages are omitted, respectively. At a fixed detection threshold of 0.7, \IDS{} achieves 0.96 accuracy with a false-positive rate of 0.08 and a mean time-to-detection (TTD) of 13.8s. It further enables early detection, raising alerts in 56\% (28/50) of ransomware cases before file encryption begins.
We open-sourced our code on \href{https://anonymous.4open.science/r/ransomware-setups-C694}{anonymous-github} and datasets at \href{http://zenodo.org/records/18502469}{zenodo}.

Our contributions are as follows:
\begin{enumerate}[nosep, leftmargin=*]
\item We integrate network, OS syscall, and HPC observations into a cross-stack detection front-end that supplies stage predictions to a lifecycle-aware global model.
\item We propose \IDS{}, a lifecycle-aware ransomware detector that distinguishes evasive ransomware from enterprise workloads with ransomware-like behaviors, including encryption activity and high-volume network traffic.
\item We evaluate lifecycle-aware detection against encryption-intensive benign workloads, emulated family profiles, omitted-stage attacks, and stalled execution, and characterize the tradeoff between early alerts and false positives.
\end{enumerate}

This paper develops and evaluates the detector that consumes readily available open-source datasets such as OpenRansom~\cite{openransom}.

%% file: content/background.tex
\label{sec:lifecycle}

\begin{figure}[tb]
    \centering
    \includegraphics[trim={0.7cm 0.3cm 0.7cm 0.3cm},clip,width=\linewidth]{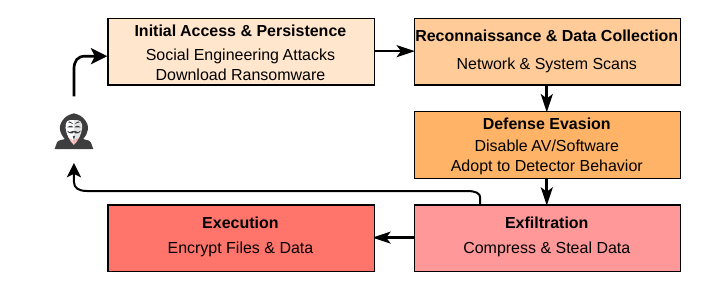}
    
    \caption{Typical stages in real ransomware campaigns.}
    \label{fig:lifecycle-flow}
\end{figure}

Ransomware encrypts victim data and demands payment to restore access. Increasingly, ransomware operators also exfiltrate data before encryption and threaten public disclosure or resale, a tactic known as \textit{double extortion}.
Prior reports~\cite{ransomhub,lockbit,revil} describe a general \textit{ransomware attack lifecycle} (\cref{fig:lifecycle-flow}) designed to maximize impact and hinder remediation.

During initial access, attackers use social-engineering techniques such as phishing or exploit known vulnerabilities in firewall devices~\cite{VPNblackcat} and public-facing services~\cite{log4jcheers}. Next, they deploy persistence tools such as Cobalt Strike or Qakbot to communicate with attacker-controlled servers and receive additional instructions or malware payloads.

Once established on a victim machine, ransomware enters the reconnaissance and lateral-movement stage. It scans local systems and networks to identify high-value targets using directory enumeration and file-name patterns. Ransomware may also extract user credentials from memory and identify connected high-value servers for compromise.

During exfiltration, attackers may transfer documents through FTP. More stealthy variants compress data to reduce their network footprint and route transfers through public-cloud services (e.g. AWS) to evade network blacklists.

To evade detection, ransomware increasingly incorporates techniques that counter defensive monitoring. Many variants periodically stall execution to evade temporal activity monitors while blending with benign program behavior. Ransomware may also identify and terminate active antivirus processes before encryption. Finally, it may delete backups to prevent system rollback and clear logs to impede forensic analysis.

In the encryption stage, ransomware encrypts selected files, typically following a hybrid cryptographic scheme: the malware generates a local asymmetric key pair, encrypts the local private key using an attacker-embedded public key, and encrypts each file with a unique symmetric key protected by the local public key. To accelerate encryption, ransomware often uses partial or intermittent encryption (e.g., encrypting only file headers) and multithreading, completing encryption in seconds to minutes~\cite{lockbit}.

%% file: content/data.tex
\label{sec:datacollection}
We train and evaluate Falcon on traces collected with OpenRansom~\cite{openransom}, a configurable emulator of post-compromise ransomware workloads. Each workload supplies network observations from \texttt{tshark}, syscall events from \texttt{trace-cmd}, and 100\,ms hardware samples from \texttt{perf}.

The attack labels used by Falcon are reconnaissance (RE), compression (F1), data transfer (F2), and encryption (EX). Compression is an optional preparation step for exfiltration. These four labels define the detector's modeled sequence; they do not imply coverage of initial compromise, persistence, or every behavior in an operational campaign. The experiments synthesize complete input traces by concatenating sampled feature vectors from these actions and from benign applications, as detailed in the experimental setup.

For false-positive evaluation, the dataset includes PhotoPrism media-serving activity~\cite{photoprism}, Filebench storage workloads~\cite{tarasov2016filebench}, Chromium browsing and cryptographic workloads, and SPEC CPU 2017 tasks. The evaluated actions and applications are listed in~\cref{tab:eval_phase}.

%% file: content/detector_design.tex
\label{sec:detector}

\begin{figure}[ht]
    \centering
    \includegraphics[width=\columnwidth]{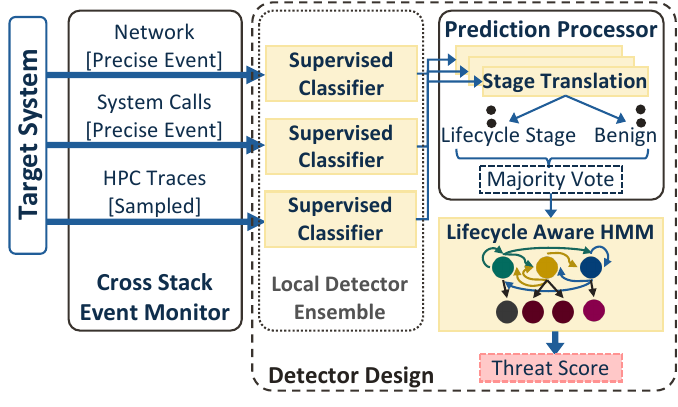}
    \caption{Cross-stack monitor collects network events, syscalls, and HPC samples. Each signal stream is independently classified to detect anomalies and infer ransomware lifecycle stages. These stage-level alerts are then processed by a LA HMM which identifies attack chains and produces a threat score.}
    \label{fig:detector_arch}
    
\end{figure}

We design \IDS{} to secure server-grade systems by operating at the root level and monitoring cross-stack signals, including network captures, syscalls, and HPC values. As shown in ~\cref{fig:detector_arch}, \IDS{} comprises a multivariate front-end with an ensemble of LDs, each assigned to a different signal source. A LA GD, implemented as a HMM, then consolidates these local detections to provide real-time alerts.

\subsection{Cross-stack Front-end}
\IDS{} is multivariate to provide cross-stack visibility into the system. Different ransomware lifecycle behaviors manifest at different layers of the computing stack; for example, encryption is more apparent in HPCs, whereas large data transfers are more visible in network captures. We view network packets, syscalls, and HPCs as a practical starting set spanning high to low layers, though this is configurable and other implementations are not constrained by our specific design. We recommend using fewer signals for simplicity, while ensuring diversity across layers to improve the likelihood of capturing ransomware and other malware activities.

\IDS{} instantiates a machine-learning (ML) pipeline for each signal source, processing fixed-width time windows with source-specific feature extraction, classification, and post-processing. While window sizes and inference frequencies need not match across streams, in this study we keep them identical for simplicity; when they differ, timestamps or another ordering mechanism is required to align predictions across signals. Each pipeline employs a supervised classifier trained on benign applications and ransomware actions. With identical window sizes, each pipeline emits a class prediction at each time step. Each classifier's prediction is translated from the application domain to the lifecycle domain. Specifically, predictions labeling benign applications or ransomware actions are reassigned to either a null value for benign predictions or the corresponding lifecycle stage of the predicted ransomware action. This translation uses a simple table lookup, defined separately for each signal pipeline. 

For each signal \(i\) with classifier \(F^{(i)}\), domain mapping \(T^{(i)}\), and time window \(w_t^{(i)}\), the cross-stack front-end computes the lifecycle-stage prediction as per ~\Cref{eq:pred}, 
corresponding to the HMM's hidden-state emissions.
\begin{equation}
p_t^{(i)} = T^{(i)}\!\big(F^{(i)}(w_t^{(i)})\big)
\label{eq:pred}
\end{equation}

\subsection{Lifecycle-Aware Back-End}

The lifecycle-aware back-end begins with a prediction processor that consolidates parallel signal-level predictions into a single per-timestep label. Our implementation uses the label with the highest local-classifier confidence as per~\Cref{eq:maj-vote}, but alternate rules, such as majority voting $y^t=\text{mode}({y_t^{(i)}})$ with ties resolved by discarding the step, or comparing aggregate confidences, are also possible.
\begin{equation}
\hat{a}_t = a_t^{(i^*)}, \quad i^* = \arg\max_{i} \, p_t^{(i)}
\label{eq:maj-vote}
\end{equation}

Following consolidation, the remaining back-end design closely follows \cite{cathis2025lapd}. Let $a = (a_1, \ldots, a_T)$ denote the consolidated per-step stage predictions; consecutive duplicates are collapsed into the emission sequence $e$ (\cref{eq:stage-classification}), replacing runs of identical stages in $a$ with a single occurrence.
\begin{equation}
e=f_{proc}(a), \quad \lvert e \rvert \leq  \lvert a \rvert
\label{eq:stage-classification}
\end{equation}

The filtered sequence $e$ is scored using an HMM with $n=4$ hidden states, corresponding to the four ransomware lifecycle stages. We modify the initial-state probabilities $S_i$ specified in~\cite{cathis2025lapd} to new values via~\Cref{eq:dropout} to reduce probability drop-off for sequences beginning in later lifecycle stages.
\begin{equation}
S_i = \frac{n-i}{\sum_{k=1}^{n} (n-k) }, \quad i \in \{1, \dots,n\}
\label{eq:dropout}
\end{equation}

Emission probabilities for each hidden state are set to 1, since the HMM cannot distinguish an undetected emission from a state transition that skips one or more stages. Beyond these modifications, we follow the standard HMM-based implementation, including auxiliary penalties for lifecycle duration and stage progression, to produce the overall threat score (\cref{eq:threat-score}).
\begin{equation}
\text{f}_\text{top}(e, a) = \text{f}_\text{HMM}(e) + \text{f}_\text{duration}(a) + \text{f}_\text{progression}(e)
\label{eq:threat-score}
\end{equation}

%% file: content/setup.tex
\label{sec:setup}
We use a three-node configuration: (i) a compromised client system, (ii) an attacker-controlled command server, and (iii) a remote NFS server. We also run a suite of benign workloads comprising of file operations, compute tasks, and web services, reflecting common enterprise tasks. Experiments are conducted on CloudLab using Intel Xeon E5-2660 v3 nodes running Ubuntu 20.04 with Linux kernel 5.15.

We use the dataset described in~\cref{sec:datacollection} to train and evaluate our detector: traces consist not of specific ransomware families but of the ransomware actions and benign behaviors described in~\cref{tab:eval_phase}. To construct input traces, we synthesize ransomware lifecycles by concatenating sampled feature vectors from benign applications and ransomware behaviors, including examples closely matching real families as well as modified evasive variants to stress-test \IDS{}. Unless otherwise specified, we randomize key parameters like application selection, execution duration, context-switch frequency, and attack actions, to capture diverse, realistic execution patterns.

\subsection{Threat Model}

We assume that an adversary has obtained an initial foothold in the target network; initial access and payload delivery are therefore outside the scope of our model. We focus on post-compromise activity on an endpoint with access to data stored on NFS-mounted volumes. The adversary seeks to identify and exfiltrate high-value data, deny access through encryption, increase ransom leverage through techniques such as double extortion, and hinder forensic analysis.

The adversary can perform reconnaissance, data exfiltration, privilege escalation, and persistent installation. They may use commodity or custom attacker tools and exploit system vulnerabilities when necessary to obtain elevated privileges. To evade detection, the adversary typically performs reconnaissance and exfiltration with regular-user privileges. Privileged operations such as deleting backups or clearing logs are, however, possible. The adversary may also throttle or omit activity to reduce the visibility.

We assume that \IDS{}'s internals are protected. Attempts to tamper with or terminate \IDS{} are assumed to trigger automated alerts, process suspension, and audit logging.
Our dataset models software-level ransomware behavior in a networked file-server environment. Physical attacks, hardware implants, supply-chain compromises, and Active Directory (AD) enumeration are outside its current scope. 

\newcommand{\rottext}[2]{\multirow{#1}{*}{\rotatebox[origin=c]{90}{{\centering #2}}}}
\begin{table}[]
\scriptsize
    \centering
    \renewcommand{\arraystretch}{1.4}
    \resizebox{\columnwidth}{!}{
    \begin{tabular}{|c|c|p{5.5cm}|c|} \hline
        \multicolumn{2}{|c|}{\textbf{Name}} & \cellcolor{white} \textbf{Description} & \textbf{Stage}  \\ \hline\hline 
        \rottext{5}{Ransomware} & Recon      & Explore target system, mount points and network  & RE \\ \cline{2-4}
                                & Compress   & Archive sensitive files -- gZip/zStd [Optional]  & F1 \\ \cline{2-4}
                                & Transfer   & Copy files/archives over network -- AWS S3/SFTP  & F2 \\ \cline{2-4}
                                
                                & AES        & Encrypt target file data using AES -- 128/256 bits & EX \\ \cline{2-4}
                                & Salsa      & Encrypt target file data using Salsa -- 128/256 bits & EX \\ \hline
        \rottext{2}{Media}      & Index      & Index target media folder for web UI             &  \\ \cline{2-4}
                                & Browse     & Browse and download media files on web UI        & \\ \hline
        \rottext{5}{Browser}    & Compute    & Web pages executing WASM crypto kernels          & \\ \cline{2-4}
                                & Download   & Web pages that downloads file (10MB - 1GB)       & \\ \cline{2-4}
                                & Browse     & Web pages that access text heavy content         & \\ \cline{2-4}
                                & Stream     & Web pages running YouTube video playback         & \\ \cline{2-4}
                                & Mix        & Mix of pages of all other web categories         & \\ \hline
        \rottext{5}{Filebench}  & File Srv   & Simulated file accesses typical to file servers  & \\ \cline{2-4}
                                & OLTP       & Simulated online transaction processing patterns & \\ \cline{2-4}
                                & Rand. R/W  & Simulated random read/write access patterns      & \\ \cline{2-4}
                                & Var Mail   & Simulated file access patterns for mail servers  & \\ \cline{2-4}
                                & Video Srv  & Simulated file access patterns for video servers & \\ \hline
        \rottext{3}{SPEC}       & gcc        & SPEC CPU-2017 GCC (rate)                         & \\ \cline{2-4}
                                & leela      & SPEC CPU-2017 LEELA (rate)                       & \\ \cline{2-4}
                                & deepsjeng  & SPEC CPU-2017 DEEPSJENG (rate)                   & \\ \hline
    \end{tabular}
    }
    \caption{Description of ransomware lifecycle stages, the variation in tool usage across stages, and the benign workload phases included in our evaluation. ``Stage'' refers only to ransomware lifecycle stages, not to benign workloads.}
    
    \label{tab:eval_phase}
\end{table}

\subsection{Environment}

To emulate an enterprise environment, we deploy a networked file server representative of a common ransomware target. The environment models a corporate setting in which an attacker can access mounted drives and shared directories to enumerate, exfiltrate, and encrypt data, while we monitor network traffic, file operations, and system resources under controlled conditions. The data-collection environment is described in~\cite{openransom}.

\subsection{Detector Implementation}
Data streams were split temporally into 70-30 training-test sets, preserving chronological order to avoid future-to-past leakage; the training set was further subdivided into training/validation subsets for hyperparameter tuning, with the test set held out exclusively for final evaluation. We followed standard ML and security-specific best practices to mitigate common pitfalls such as data leakage, unrealistic threat models, and flawed evaluation protocols~\cite{sommer2010outside, arp2022and}.

Signals were sampled into 0.7-second windows with a 0.1-second stride, and each window underwent signal-specific feature extraction. 
For HPCs, values were averaged within each window to create feature vectors. 
Syscalls windows were converted to feature vectors containing syscall count, maximum, minimum, mean, standard deviation, and peak-to-peak values. 
For network windows, features included packet count, maximum and minimum packet lengths, standard deviation of packet lengths, number of unique sources and destinations, and percentages of SSH, NFS, ARP, and TCP protocol usage.

We deploy one local detector (LD) per signal stream, for a total of three LDs. Each LD is implemented as a scikit-learn decision tree using default hyperparameters. Using the stages defined in~\cref{tab:eval_phase}, we initially assign a distinct class to each action and then hierarchically merge classes until all confusion-matrix diagonal entries exceed 90\%. Because each signal stream captures different behavioral characteristics, each classifier uses a signal-specific class mapping and feature-extraction pipeline.

\IDS{} uses an HMM with four hidden states to map to the 4 ransomware stages described in ~\cref{tab:eval_phase}. The configurable constants $C_\text{FB}$, $C_{duration}$, $C_{progression}$, are set to 2, 0.1, and 0.1, respectively. We evaluate four detector variants, each using a different score combination: \texttt{LA} uses only $f_\text{HMM}$, \texttt{LAP} adds $f_{progression}$, \texttt{LAD} adds $f_{duration}$; and \texttt{LAPD} uses all scores.

%% file: content/evaluation.tex
\label{sec:results}

We first isolate the contributions of lifecycle awareness and cross-stack signal sampling, then evaluate \IDS{} against emulated real-world ransomware families. We next characterize its operating range under evasive attacks and examine time insensitivity, explainability, the tradeoff between early detection and false-positive reduction, and deployment overhead.

\subsection{Motivation}
\label{subsec:motivation}

\textbf{Lifecycle-Awareness:} 
We replicate a lifecycle-unaware detector based on the ADFA dataset of benign and malicious system-call traces~\cite{creech2013semantic}, referred to here as the ADFA detector, and show that it is insufficient for detecting ransomware in modern environments. The original detector maps system calls to semantic features and uses an extreme learning machine (ELM) as a one-class classifier trained only on benign samples. Because several parameters and algorithmic choices were unspecified, we could not reproduce the reported performance. Instead, we obtained comparable results using a multi-layer perceptron (MLP) trained as a binary classifier on benign and malicious samples. The original authors characterize the ELM as a faster-training MLP variant, suggesting that this substitution should not materially affect detection outcomes~\cite{creech2013semantic}.

\begin{figure}[]
    \centering
    \includegraphics[width=\columnwidth]{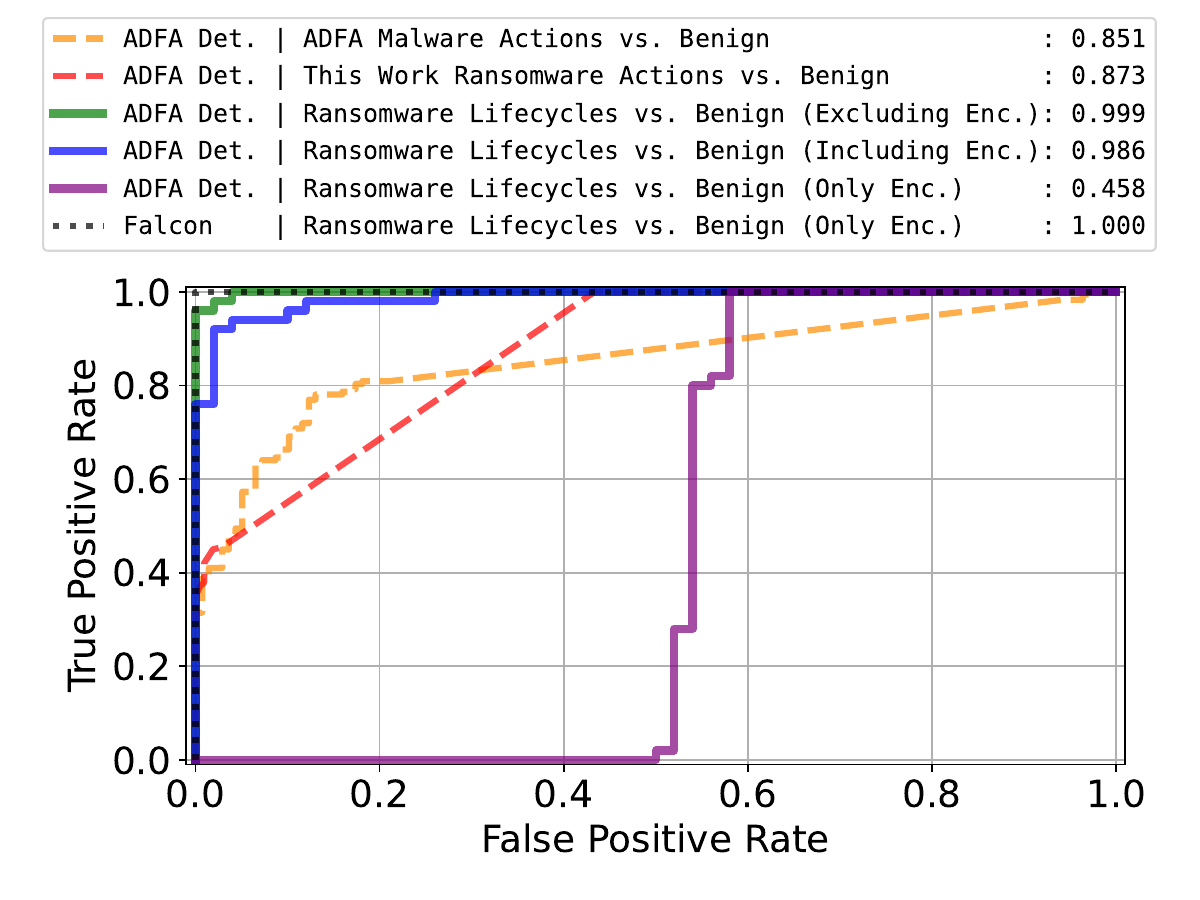}
    \caption{Replicated ADFA Detector verified against its original dataset and then tested against the modern ransomware lifecycles collected in this work. The ADFA detector is unable to distinguish ransomware lifecycles from benign encryption.}
    
    \label{fig:adfa_replication}
\end{figure}

\cref{fig:adfa_replication} reports receiver-operating-characteristic area-under-the-curve (ROC-AUC) values across several detection settings. On the original ADFA dataset, the replicated ADFA detector distinguishes malware actions from benign behavior with an ROC-AUC of 0.851 (orange dotted line). It performs similarly on our dataset when distinguishing individual malicious actions from benign behavior, achieving an ROC-AUC of 0.873 (red dotted line).
We next evaluate a more realistic setting using complete ransomware lifecycles synthesized from our dataset. When benign traces exclude encryption, denoted \texttt{Benign (Exclude Enc.)}, the detector achieves near-perfect performance with an ROC-AUC of 0.999 (green line). However, this setting is optimistic: benign workloads, particularly in cloud environments, may perform encryption, and encryption activity alone does not reliably distinguish benign from malicious behavior. Practical ransomware detection therefore requires contextual information from behaviors surrounding encryption rather than encryption signals alone.

When benign traces include encryption, denoted \texttt{Benign (Including Enc.)}, performance declines but remains high, with an ROC-AUC of 0.986 (blue line). Where encryption is the sole benign behavior, \texttt{Benign (Only Enc.)}, the ADFA detector cannot distinguish ransomware lifecycles from encryption-intensive benign workloads, achieving an ROC-AUC of 0.458 (purple line). As a reference, \IDS{} achieves an ROC-AUC of 1.0 in the same setting by leveraging LA, cross-stack behavioral context.

\begin{figure}[]
    \centering
    \includegraphics[width=\columnwidth]{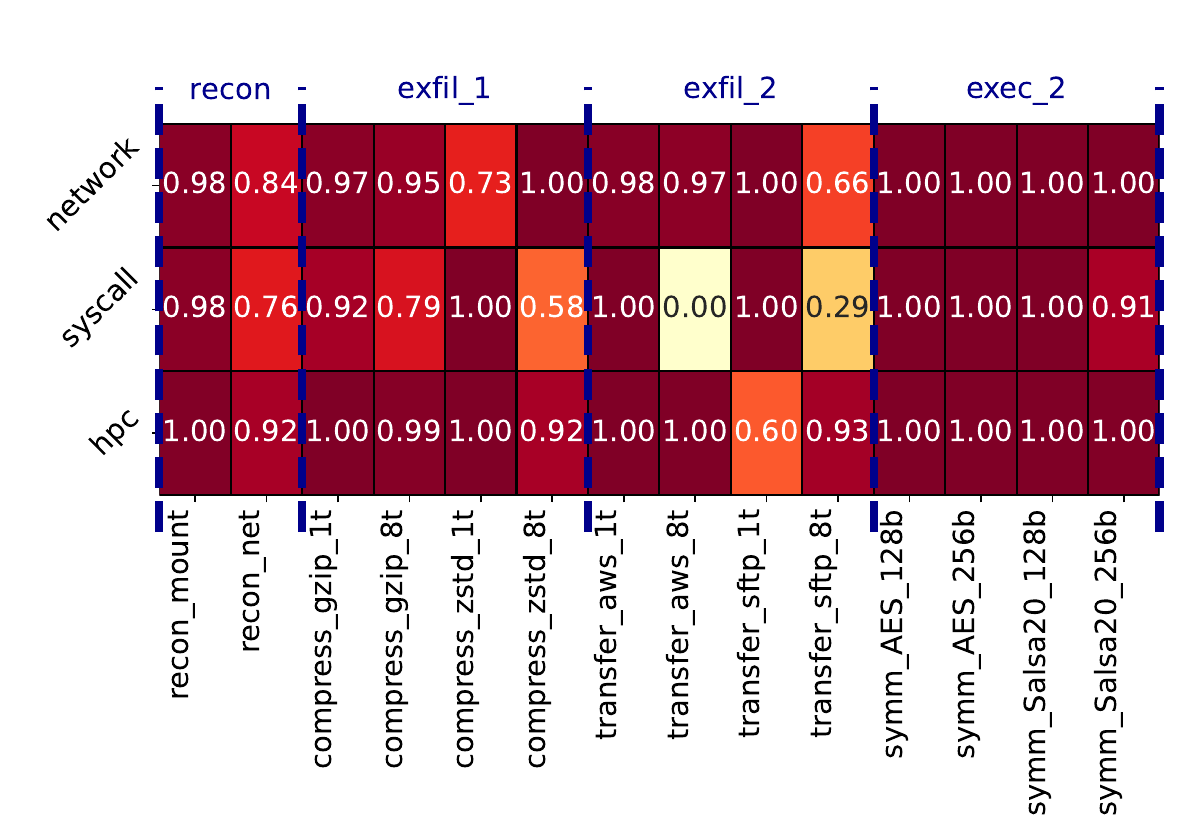}
    \caption{Classifier accuracy across layers and ransomware actions. Average accuracy is high but prediction gaps can be identified for all detectors; no detector dominates the others.}
    \label{fig:heatmap}
\end{figure}

\textbf{cross-stack Monitoring:} \Cref{fig:heatmap} plots LD accuracy for each ransomware action. Although all LDs achieve high average accuracy, each exhibits action-specific classification gaps. Because these gaps are often non-overlapping, cross-stack detection can improve robustness by allowing LDs to complement one another. Some results may appear counterintuitive. For example, the network LD identifies compression and encryption, whereas the HPC LD identifies data transfers. However, each LD is trained against the full set of benign behaviors, including idle behavior. These results therefore indicate that the signals distinguish idle traces from traces containing encryption or compression, even at the network layer, because these actions access NFS shares.

\subsection{Ransomware Family Emulation}

\begin{figure}[tb]
    \centering
    \includegraphics[width=\columnwidth]{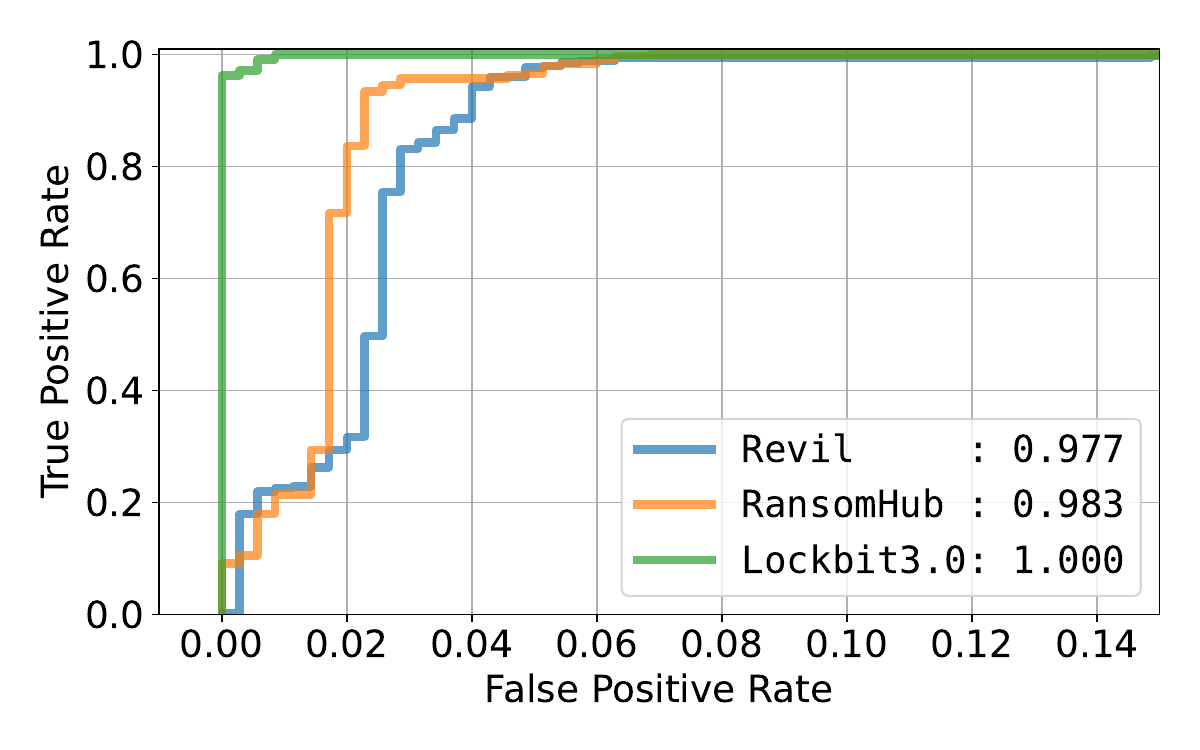}
    \caption{LA detector distinguishing lifecycles of emulated ransomware families from mixed-application traces.}
    \label{fig:ransomware_instances}
\end{figure}

To evaluate our detector on realistic ransomware campaigns, we recreate lifecycle stages of representative families (\cref{tab:ransomware-families}), which encapsulate key behaviors from the original attack samples but are stripped of severe infiltration and lateral-movement capabilities for safe study in an academic setting. Detector performance on these campaigns is shown in~\cref{fig:ransomware_instances}: the detector shows strong detection across all families, with LockBit 3.0 showing improved detectability due to its compression (\texttt{F1}) stage.

Our benign traces use four application switches, matching the number of stages in a full ransomware lifecycle. This provides control, as unique benign applications within a trace tend to be misclassified as distinct ransomware actions, increasing the likelihood of resembling a true attack lifecycle. Matching context-switch counts ensures a fair comparison, and all experiments featuring ROC-AUC metrics use balanced classes.

\begin{table*}[t]
\centering
\footnotesize
\renewcommand{\arraystretch}{1.2}
\begin{tabularx}{\textwidth}{|l|>{\raggedright\arraybackslash}X|l|>{\raggedright\arraybackslash}X|l|}
\hline
\textbf{Family} & \textbf{RE} (Recon) & \textbf{F1} (Compress) & \textbf{F2} (Data Copy) & \textbf{EX} (Encrypt) \\
\hline
\hline
Revil & Scan network and mounted drives & None & SFTP server with Rclone & AES-256 or Salsa20\-256\\
\hline
Ransom\-Hub & Scan network & None & S3 Bucket with Rclone  & AES-256  \\
\hline
Lockbit 3.0 & Scan network and mounted drives & Gzip & S3 Bucket with Rclone & AES-256 \\
\hline
\end{tabularx}
\caption{These evaluation profiles follow family descriptions in MITRE ATT\&CK~\cite{lockbit,ransomhub,revil} and~\cite{openransom}.}
\label{tab:ransomware-families}
\end{table*}

\subsection{Detector Operating Range}

\begin{figure}[tb]
    \centering
    \includegraphics[width=\columnwidth]{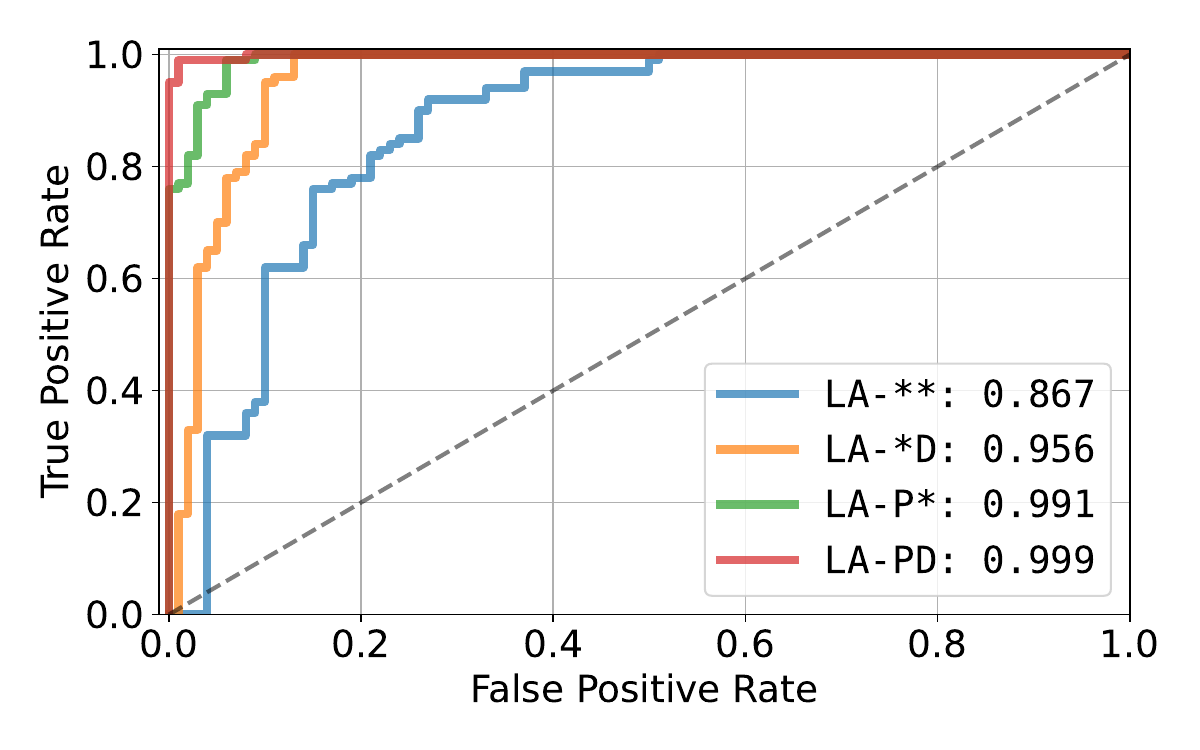}
    \caption{LA detector variants distinguishing full ransomware attacks from mixed-application traces.}
    \label{fig:roc_curves_la_variations}
    
\end{figure}

\textbf{Detector Variants:}
As emulated real-world malware families did not stress test the \IDS{}, we next evaluate its operating range. We first compare detector variants as described in ~\cref{sec:setup}. Full-lifecycle results against mixed-application benign traces are shown in ~\cref{fig:roc_curves_la_variations}, where the full variant, with both density and progression penalties performs best.

\begin{figure}[tb]
    \centering
    \includegraphics[width=\columnwidth]{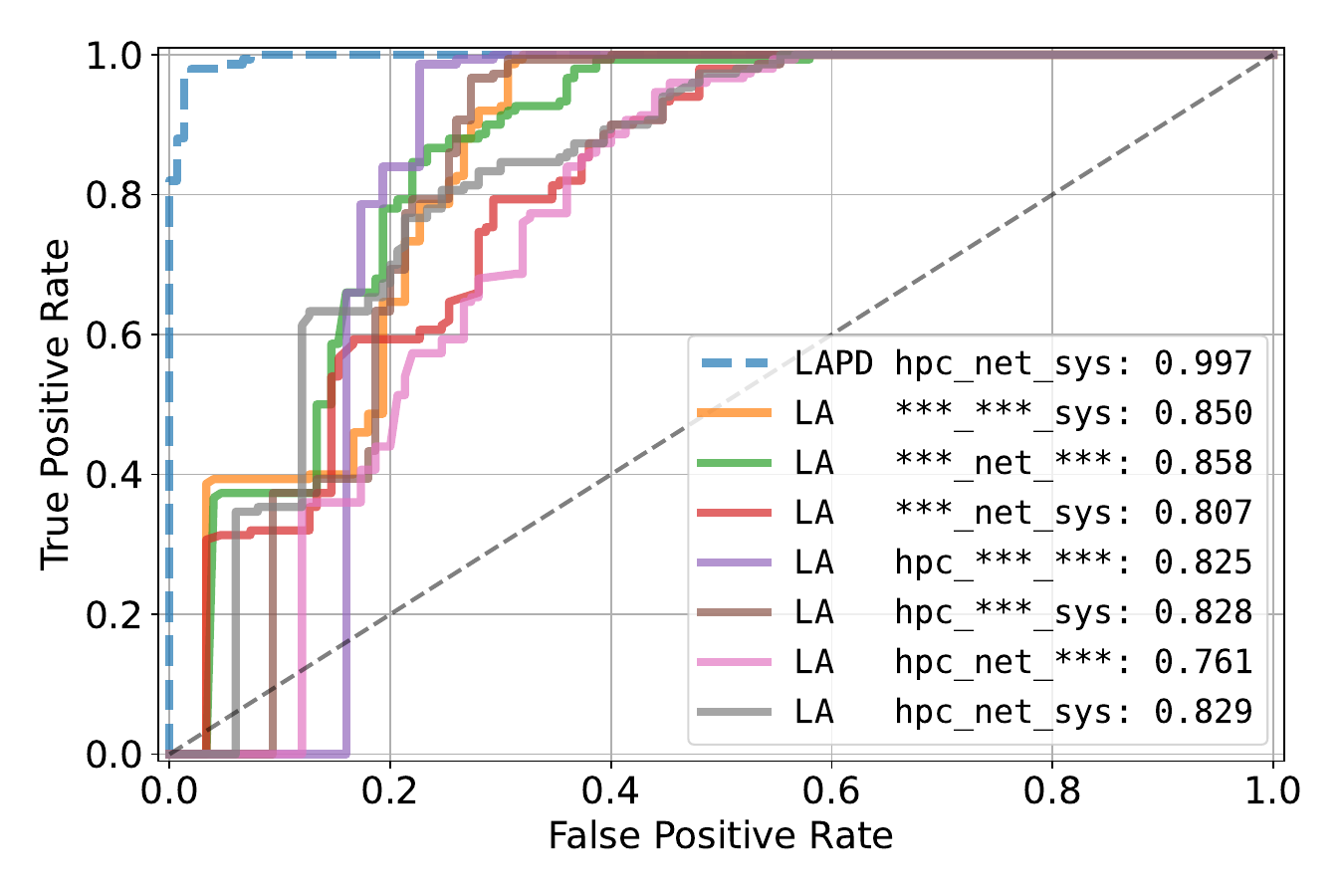}
    \caption{ROC curves when detectors omit different monitoring signals. Performance generally degrades as signals are removed, since each provides information not captured by the others. We also observe signal interference, where incorrect predictions from one local detector override correct predictions from another and reduce overall detection performance.}
    \label{fig:signal_selection}
    
\end{figure}

\textbf{cross-stack Study:}
We next omit signal sources to explore the effect of cross-stack monitoring on detection results in ~\cref{fig:signal_selection}. Here, \texttt{hpc} denotes HPCs, \texttt{net} denotes Tshark packet captures, and \texttt{sys} denotes Linux syscalls. For \texttt{LAPD}, removing signals has little effect, indicating that cross-stack monitoring is unnecessary in this setup. In contrast, signal selection substantially affects the reduced-performance \texttt{LA} detector: using a single source yields ROC--AUC values of 0.825 for \texttt{hpc}, 0.858 for \texttt{net}, and 0.850 for \texttt{sys}, suggesting that single-signal monitoring remains effective. For \texttt{LA}, combining \texttt{hpc}, \texttt{sys}, and \texttt{net} reduces performance, suggesting interference among LDs when their predictions are consolidated. Although the LDs are identical in \texttt{LA} and \texttt{LAPD}, the additional components in \texttt{LAPD} make the GD more robust to local mis-predictions. Consequently, we did not observe the expected benefit of cross-stack sampling, where monitoring multiple signals together improves performance.

\begin{figure}[tb]
    \centering
    \includegraphics[width=\columnwidth]{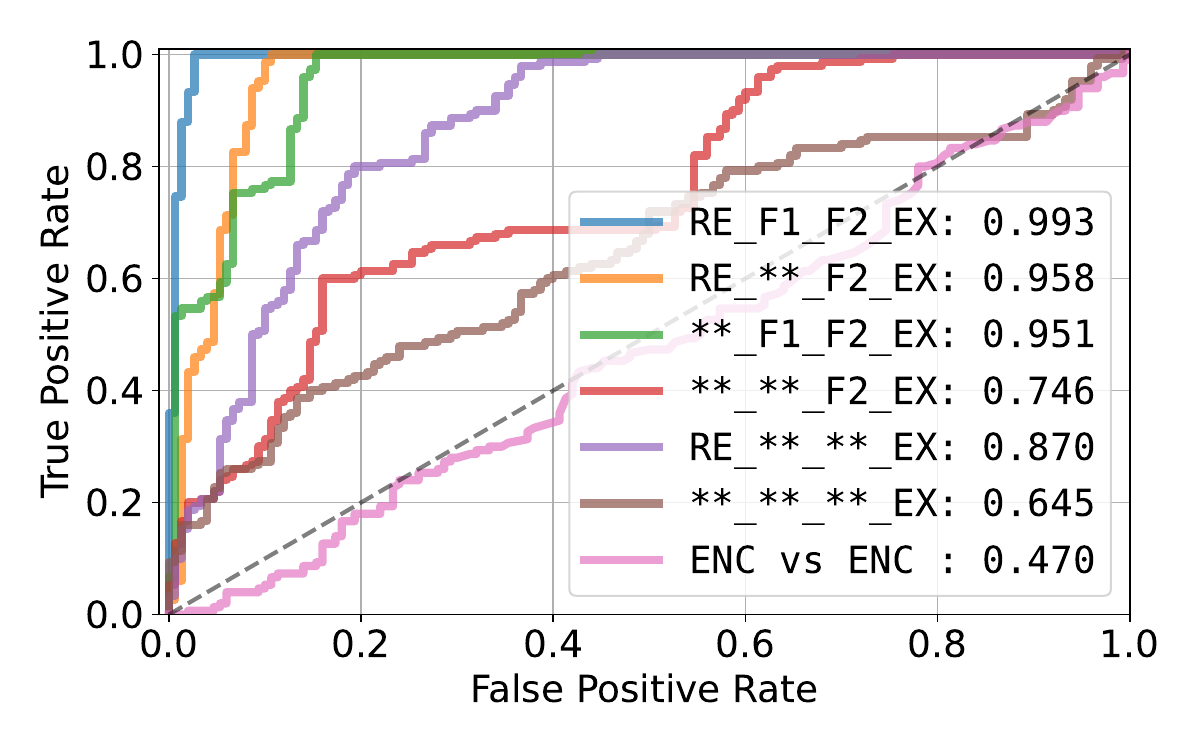}
    \caption{ROC curves for ransomware lifecycles omitting various optional stages. The results show that attackers can trade off attack completeness for evasiveness by omitting stages, with some omissions having a greater effect than others. Detection is weakest when only the \texttt{EX} stage is executed, highlighting the value of LA ransomware detection.}
    \label{fig:attack_flow_variations}
    
\end{figure}

\textbf{Evasion by Omitting Lifecycle Stages:}
A ransomware attack may not traverse every stage of the ransomware lifecycle; an adversary may omit stages, trading attack precision and completeness for speed and evasiveness. We therefore evaluate multiple stage sequences, called flows, in ~\cref{fig:attack_flow_variations}. A full flow, denoted \texttt{RE\_F1\_F2\_EX}, comprise of Reconnaissance, Exfiltration-1, Exfiltration-2, and Execution stages, described in ~\cref{tab:eval_phase}. We also test plausible subsets that attackers may employ such as omitting reconnaissance or one of the exfiltration stages, while excluding nonsensical flows such as omitting execution or performing \texttt{F1} without the corresponding \texttt{F2}. As expected, full lifecycles are easiest to detect, and detection degrades as stages are removed. Notably, \texttt{**\_**\_F2\_EX} and \texttt{RE\_**\_**\_EX} achieve ROC--AUCs of 0.746 and 0.870, respectively, despite both comprising two stages, indicating that performance depends not only on how many stages occur but also how well their behavior is captured by local detectors. In our setting, the detector captures reconnaissance activity more reliably than the exfiltration-2 activity. Detection degrades substantially when only the exfiltration stage is present, underscoring the value of modeling additional lifecycle stages. This result indicates that benign workloads exhibit encryption and other behaviors that resemble ransomware, making lifecycle awareness necessary for robust detection. As a sanity check, \texttt{ENC vs ENC} compares benign encryption traces with ransomware traces containing only the execution stage. As both contain identical encryption activity, they should not be distinguishable. Thus, \IDS{} achieves a ROC-AUC of 0.47.

\textbf{Evasion by Stalling:}

\begin{figure}[tb]
    \centering
    \includegraphics[width=\columnwidth]{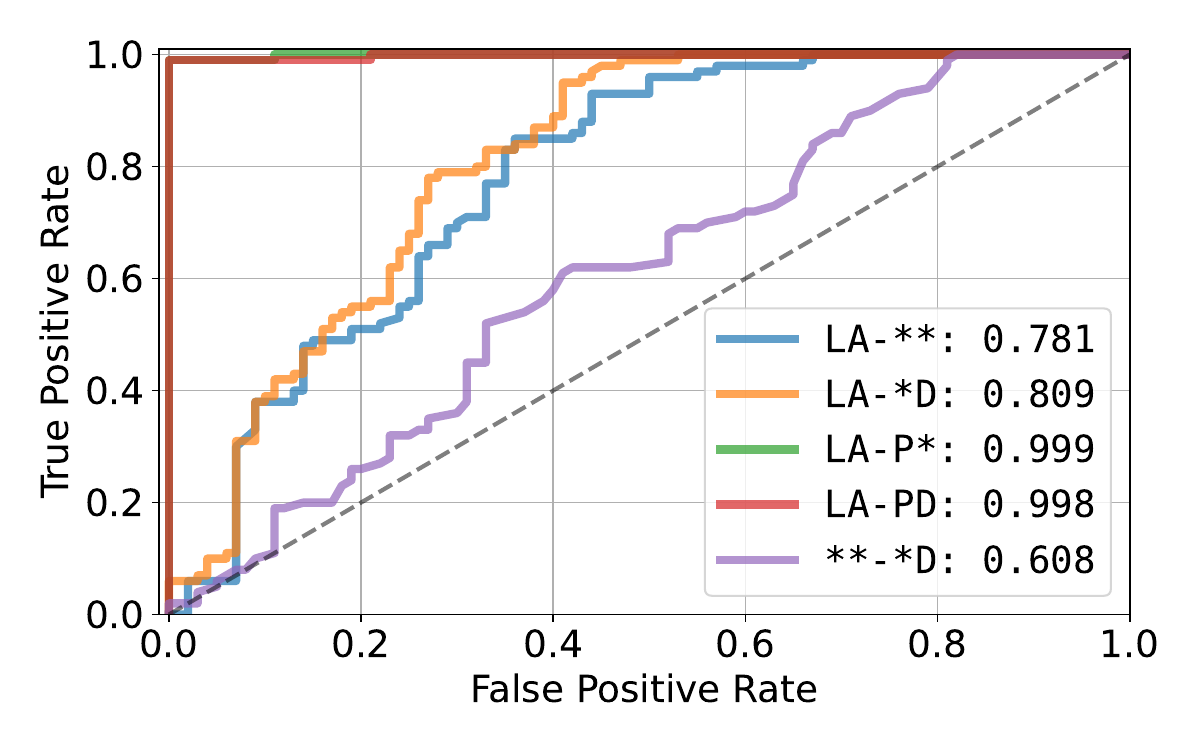}
    \caption{ROC curves for LA detectors and a density-based detector against a stalled ransomware attack. While stalling readily evades the density-based detector, LA detectors experience only partial degradation.}
    \label{fig:density_evasion}
    
\end{figure}

Attackers may evade behavioral detectors by reducing the magnitude of ransomware's behavioral deviations. For example, shortening or slowing compression and encryption, or interleaving brief malicious bursts with long benign intervals, to obscure activity as noise. This strategy is known to be effective against density-based detectors, whose threat scores depend on LD alarm counts within a fixed time window. We show in~\cref{fig:density_evasion} that such evasive strategies defeat a density-based detector while failing against ours.
As our framework is LA, its threat score depends more on which lifecycle actions occur and in what order, rather than on the timing or spacing between events. Performance may slightly degrade on traces containing brief malicious activity interleaved with long periods of benign application switching. However, \IDS{}'s results, particularly for variants that use the propagation penalty, remains substantially better than that of a density-based detector.

\subsection{Time Sensitivity}

\begin{figure}[tb]
    \centering
    \includegraphics[width=\columnwidth]{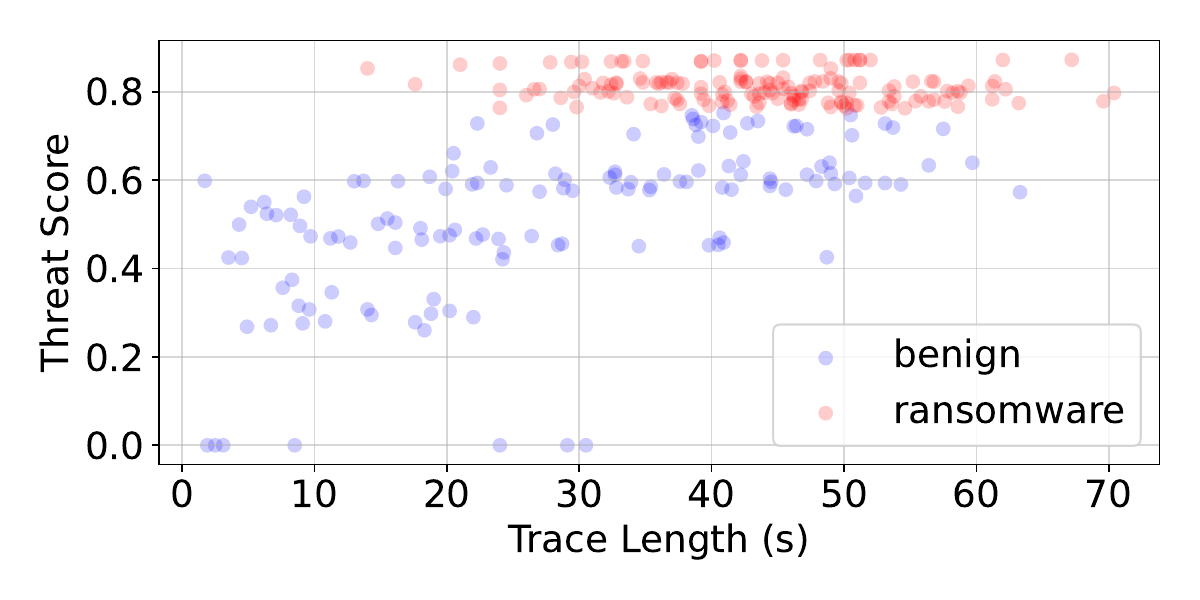}
    \caption{Threat scores for benign and malicious traces of various durations. Benign scores remain insensitive to time and context switches, saturating below ransomware scores.}
    \label{fig:trace_length_scores}
    
\end{figure}

\textbf{Effect of Trace Length and Context-Switches:}
Longer benign traces may contain enough application switches to resemble a ransomware lifecycle, potentially increasing false positives. To examine this effect,~\cref{fig:trace_length_scores} plots threat score as a function of trace length. We extend benign traces by adding application switches and ransomware traces by lengthening each lifecycle stage. Ransomware trace length does not correlate with threat score, while benign scores stabilize below ransomware levels, preserving separability.

\begin{figure}[tb]
    \centering
    \includegraphics[width=\columnwidth]{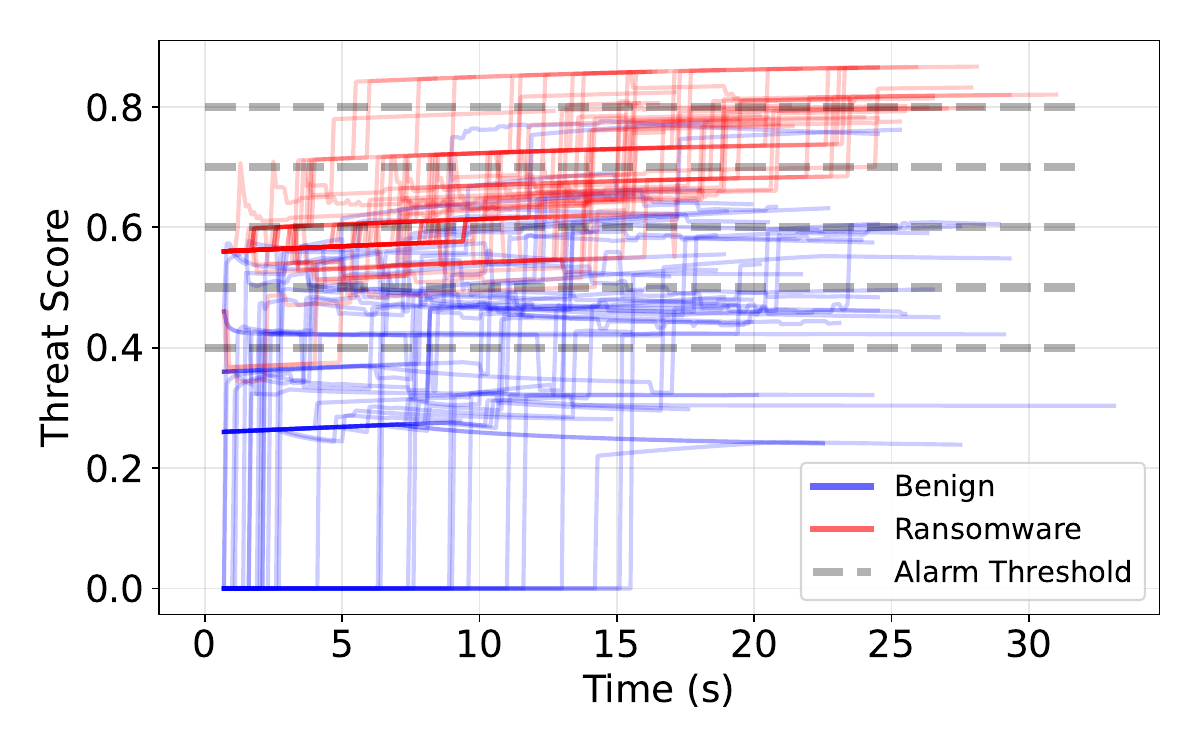}
    \caption{Each line represents a trace's threat score over time. Plotting trace scores allows for visualization of ransomware progressing through its attack lifecycle. Potential alarm thresholds visualize tradeoff between early detection and accuracy.}
    \label{fig:scores_over_time}
    
\end{figure}

\textbf{Threat Score Over Time:}
A key benefit of a LA detector is that, given an acceptable false-alarm rate, it can alert users during early lifecycle stages and enable intervention before exfiltration or encryption occurs. \Cref{fig:scores_over_time} illustrates this capability by plotting \IDS{}'s threat score over time for benign and ransomware traces. The score decreases when LD alarm density declines or when the HMM infers that the observed action sequence is less consistent with a true attack. Conversely, the score increases when the HMM observes actions consistent with a ransomware lifecycle or applies the stage-progression penalty. Thus, the threat score rises stepwise as ransomware advances through its lifecycle stages.
In deployment, \IDS{} continuously processes streamed signals and maintains a real-time threat score. An alert is issued when this score exceeds a configurable threshold. Lower thresholds prioritize earlier detection, potentially preventing damage at the cost of increased false positives; higher thresholds reduce false positives but may delay response. The thresholds shown in \cref{fig:scores_over_time} illustrate this trade-off, including the potential to detect ransomware before exfiltration.
A threshold of $0.7$ provides a reasonable operating point, although the optimal threshold depends on deployment context. At $0.7$, \IDS{} achieves 96\% accuracy, a true-positive rate of 1.0, a false-positive rate of 0.08, and an F1 score of 0.96. It also achieves a mean time to detection of 13.8s, with 28 of 50 ransomware traces detected before encryption begins.

\subsection{Deployment Overhead}

\begin{table}[t]
\centering
    \setlength{\tabcolsep}{1pt}
    \resizebox{1.01\columnwidth}{!}{
    \begin{tabular}[t]{|c|c|c|c|c|c|}
\hline
\textbf{Config} & \textbf{\shortstack{Data\\Loading}} & \textbf{\shortstack{Feature\\Extraction}} & \textbf{\shortstack{Local\\Inf}} & \textbf{\shortstack{Global\\Inf}} &
\multicolumn{1}{c|}{
  \begin{tabular}{@{}c@{}}
    \textbf{Total} \\[-2pt]
    \cellcolor{gray!20}\textbf{Window Total}
  \end{tabular}
} \\
\hline
S:0.1 F:1 & 0.129 & 0.173 & 0.001 & 1.330 & 1.633 s \\
          & \cellcolor{gray!20}0.108 & \cellcolor{gray!20}0.145 & \cellcolor{gray!20}0.001 & \cellcolor{gray!20}1.114 & \cellcolor{gray!20}1.368 ms \\
\hline
S:0.2 F:1 & 0.133 & 0.189 & 0.001 & 0.357 & 0.680 s \\
          & \cellcolor{gray!20}0.222 & \cellcolor{gray!20}0.316 & \cellcolor{gray!20}0.002 & \cellcolor{gray!20}0.598 & \cellcolor{gray!20}1.138 ms \\
\hline
S:0.5 F:1 & 0.146 & 0.123 & 0.001 & 0.070 & 0.340 s \\
          & \cellcolor{gray!20}0.609 & \cellcolor{gray!20}0.516 & \cellcolor{gray!20}0.003 & \cellcolor{gray!20}0.294 & \cellcolor{gray!20}1.422 ms \\
\hline
S:0.1 F:5 & 0.146 & 0.172 & 0.001 & 0.272 & 0.593 s \\
          & \cellcolor{gray!20}0.123 & \cellcolor{gray!20}0.144 & \cellcolor{gray!20}0.001 & \cellcolor{gray!20}0.229 & \cellcolor{gray!20}0.496 ms \\
\hline
S:0.1 F:10 & 0.139 & 0.182 & 0.002 & 0.148 & 0.470 s \\
           & \cellcolor{gray!20}0.117 & \cellcolor{gray!20}0.152 & \cellcolor{gray!20}0.001 & \cellcolor{gray!20}0.124 & \cellcolor{gray!20}0.393 ms \\
\hline
\end{tabular}
    }
\caption{Detector runtime overhead by configuration and processing stage. S denotes the window stride and F the global detector update frequency; larger S and F reduce overhead but increase detection latency, potentially degrading accuracy. All prior plots use S:0.1 F:1.
}
    \label{tab:runtime-breakdown}
  
\end{table}

The measurements below concern Falcon's feature extraction and inference pipeline.

\textbf{Detector Overheads:} Table~\ref{tab:runtime-breakdown} reports the overheads of an unoptimized Python implementation of Falcon across different window strides (\textit{S}) and GD update frequencies (\textit{F}). Under the default configuration,(\textit{S} = 0.1, \textit{F} = 1), processing a 2-minute trace with a 0.7s window size produces 1,194 windows and requires 1.63 s total, or 1.4 ms per window. Feature extraction across all three signal types takes at most 190 ms and LD inference takes only 2 ms.

The GD is the dominant source of runtime overhead, requiring 1.33s under default configuration. This cost arises because the HMM re-executes the forward algorithm over the currently available sequence at each update. However, this cost remains practical: even for a sequence length of 10{,}000, a single HMM inference requires only 3.88 ms. Moreover, because benign activity is largely filtered out by the LDs and subsequent sequence processing, the HMM input sequence grows only when malicious activity is detected and, even then, sublinearly with respect to sample count.

Table~\ref{tab:runtime-breakdown} highlights the latency-overhead tradeoff. Increasing the window stride \textit{S} reduces runtime overhead by decreasing the number of evaluated windows, but increases detection latency and the risk of missing short-lived activity. Similarly, increasing the update frequency parameter \textit{F} reduces global detector cost by updating the top-level threat score less often, at the expense of greater time-to-detect. \IDS{}'s overhead is modest and tunable, allowing deployments to balance responsiveness against computational cost.

Memory overhead is likewise modest: serialized local decision-tree models are each under 2MB, and the global HMM occupies only a few KB.

%% file: content/discussion.tex
\subsection{Limitations}

Our LD ensemble uses supervised classifiers trained on established ransomware lifecycle stages. Although the configurable dataset supports broad parameter sweeps during training, a sophisticated adversary may attempt to abuse learned patterns to evade detection: for instance, by throttling encryption or data-copy rates to extremely slow levels, or through behavioral mimicry with benign workloads that exhibit similar activity. While prior work has demonstrated power-mimicry attacks~\cite{wei2019using}, consistently reproducing benign behavior across network, OS, and hardware signals simultaneously is substantially more challenging.

Our dataset currently provides malicious activity sequences at the granularity of Linux process IDs. Colluding attackers may distribute attack stages across multiple processes, potentially reducing detection effectiveness.  Extending monitoring to all process groups could improve coverage but risks excessive alerts and fatigue. A more promising direction is to incorporate user- and service-level identities alongside process IDs. While such identities can also be compromised, doing so across multiple identities in the same environment raises the burden on the adversary.

\IDS{}'s design assumes trusted execution in a privileged kernel context. Any attempts to terminate or disable the monitoring service immediately trigger an alert associated with the offending process. The detection logic can also be embedded directly in the kernel, eliminating the user-space monitoring.

\subsection{Future Work}

Our open-source dataset represents common ransomware tools and techniques for synthetic emulation, but not all features of advanced variants. The configurability and portability tradeoff imposes design constraints: highly evasive malware written in low-level or assembly languages, packed or obfuscated binaries, and initial-access or beacon communication techniques fall outside the emulator's current scope.

Although \IDS{} leverages three primary signal sources, additional sources could further improve malicious-task identification: contextual logs (e.g., \texttt{auditd}, system, and container logs) can reveal anomalous user activity and compromised services, and are well suited for language-model-based analysis as shown by AirTag~\cite{ding2023airtag}. Low-level hardware signals such as power traces may also offer early indicators of reconnaissance and persistence, as shown by LAPD~\cite{cathis2025lapd}.

\IDS{} enables the GD to weigh early lifecycle stages more heavily, detecting execution-phase impact with fewer observations. However, \IDS{} currently provides detection only, without automated response or mitigation.

Modern cloud platforms, with their scalable, replicated microservices, offer opportunities for automated remediation based on threat scores and SLA thresholds. While prior work provides file- and device-level rollback for affected files (e.g., ShieldFS~\cite{continella2016shieldfs}, PayBreak~\cite{10.1145/3052973.3053035}, Redemption~\cite{kharraz2017redemption}, SSD-Insider~\cite{icdcs18ssdinsider}), orchestration platforms could further throttle traffic, isolate compromised services, or quarantine affected nodes to limit lateral movement without human intervention to reduce alert fatigue and improve sec-admin effectiveness.

%% file: content/related_work.tex
We focus on behavioral detection and lifecycle models.

\textbf{ML-Based Ransomware Detection:}
Static analysis (e.g., antivirus signatures and file metadata) is limited to known malware and ineffective against zero-day threats, motivating dynamic behavioral analysis. File-system behavior has been central to this line of work: Unveil~\cite{kharaz2016unveil} identified rapid file traversal and encryption as core indicators, while ShieldFS~\cite{continella2016shieldfs} and CryptoLock~\cite{cryptolock} added file-similarity hashing and cryptographic-primitive checks. Kharraz et al.~\cite{10.1007/978-3-319-20550-2_1} showed that system-call-based detectors can be evaded through minor behavioral mutations and proposed monitoring the NTFS Master File Table (MFT) as an alternative. However, these findings predate a decade of subsequent evolution in ransomware and defensive techniques.

Beyond file activity, detectors have leveraged network telemetry, syscalls, HPCs, and other signals~\cite{creech2013semantic,invernizzi2014nazca,hofmeyr1998intrusion,kazdagli2016quantifying,nkongolo2021ugransome1819}. However, such single-signal approaches often assume the limited cryptography and predictable I/O of end-users. Cloud platforms, CDNs, and databases instead exhibit randomized access and pervasive encryption, elevating false positives when detectors rely on one modality~\cite{multiclassifier,hardlite,HASP24ransom}.

Collaborative intrusion detection systems (CIDS) that integrate network, kernel, and application signals were developed to improve detection performance~\cite{1254328,vasilomanolakis2015taxonomy}. Although prior CIDS work employs multi-variate detection, they have not considerd lifecycle analysis of malware~\cite{wa2024rfsa,10735651}.
Separately, lifecycle-aware perspectives are well documented across industry and academia~\cite{strom2018mitre,iotmalwarelifecycle2021,alsaheel2021atlas,ding2023airtag,kok2019ransomware,alraizza2023ransomware}, but existing detectors stop short of encoding lifecycle structure end-to-end: \cite{alam2020rapper} evaluated HMMs but reported best results with an extreme learning machine without lifecycle encoding; \cite{lifecycleMalwareAnalysis2014} proposed leveraging lifecycle knowledge with limited implementation detail; and \cite{cathis2025lapd} encoded lifecycle knowledge for power-based malware detection. To our knowledge, this work is the first to train a detector explicitly on ransomware lifecycles end-to-end.

%% file: content/ack.tex
We thank IBM Security Research team members, especially Manoj Kumar, for the regular discussions and valuable feedback. 
This work was supported in part by ACE, one of the seven centers in JUMP 2.0, a Semiconductor Research Corporation (SRC) program sponsored by DARPA.

%% file: content/conclusion.tex
\label{sec:conclusion}

We present a lifecycle-aware framework for ransomware detection, combining cross-stack network, system, and hardware monitoring with a two-stage local-global detector, 
trained and evaluated using the OpenRansom dataset~\cite{openransom}. Our detector achieves 0.96 accuracy at a 0.08 false positive rate (0.7 threshold), with ROC-AUC above 0.99 across full lifecycles and stalling evasive attacks. This work demonstrates the value of lifecycle knowledge and multi-layer signals for robust, early, automated ransomware defense.